\documentclass{article}
\usepackage{arxiv}
\usepackage[numbers,sort&compress]{natbib}

\usepackage{graphicx}
\usepackage{subfigure}
\usepackage{eurosym}
\usepackage{amsmath}
\usepackage{url}

\title{Secure Spatiotemporal Authentication Through 3D-Printed Tangibles}
\author{Fabian Mai \\
  Technical University of Berlin\\
  Berlin\\
  Germany\\
  \texttt{f.mai@campus.tu-berlin.de}\\
  \And
  Timo G\"{o}tzelmann \\
  Nuremberg Institute of Technology (TH N\"{u}rnberg)\\
  Kesslerplatz 12\\
  Germany\\
  \texttt{Timo.Goetzelmann@th-nuernberg.de}\\
}
\date{}

\renewcommand{\shorttitle}{Secure Spatiotemporal Authentication Through
3D-Printed Tangibles}

\begin{document}
\maketitle

\begin{abstract}
This paper presents a passive tangible authentication approach that uses hidden conductive structures in 3D-printed objects to enable input on unmodified commodity touchscreens (CapTokens). Internal conductive paths, algorithmically generated using A* routing, connect touch points on the object's surface to contact points on its underside, translating user interactions into a sequence of touchscreen events. Rather than relying on a static identifier, the approach combines a physical conductive structure with knowledge of an input sequence. Its security rationale is that observing the interaction alone should be insufficient to reproduce the required input without access to the corresponding tangible or a functional replica. Technical testing demonstrates the feasibility of generating sequential touch events with single-object designs while concealing the internal routing within an opaque body. A user study with 15 participants examined whether users could operate the tangibles through an exemplary PIN-like task involving four-digit codes. Across 540 digit entries and 135 codes, participants achieved accuracy rates of 99.44\% and 98.52\%, respectively. These findings support the usability of the input mechanism after instruction and practice. Qualitative feedback identified opportunities to improve grip, interface presentation, and input layout. Fabrication constraints, capacitive bridging, and the need for systematic security evaluation remain limitations. CapTokens provide a foundation for low-cost, battery-free tangible authentication that embeds input mappings directly into physical objects.
\end{abstract}


\section{Introduction}
\label{ch:intro}
Security in digital systems frequently relies on Multi-factor authentication (\textit{MFA}) methods, typically involving multiple devices or interfaces, such as smartphones and external hardware tokens~\cite{Ometov2018Multi-factorSurvey, Marky2022NahAuthentication}. While enhancing security, these methods often lead to inconvenience and reduced usability, as users must manage complex devices and interactions. This motivates research into exploring more seamless authentication solutions that integrate security features into intuitive physical interactions.

Tangible User Interfaces (\textit{TUIs}) offer a natural, physical means of interacting with digital information, bridging the gap between digital and physical worlds~\cite{Ishii1997TangibleAtoms, Yu2010EnablingPanels, Ullmer2000EmergingInterfaces}. By embedding authentication into tangible objects, users can benefit from more natural interactions. It provides user-friendly security and eliminates the need for additional active devices. As an underlying input technology, Projected Capacitive Touch (\textit{PCT}) frequently serves as the foundation for \textit{TUIs}. Commonly used in modern smartphone and tablet screens, \textit{PCT} is known for its durability, responsiveness, and intuitive multi-touch capabilities~\cite{Barrett2010Projected-capacitiveTechnology, Higgins2012Multi-touchLearning}. Even though capacitive screens excel in direct finger interactions, recent research has increasingly explored their potential in tangible interactions~\cite{gotzelmann_capcodes:_2016, Voelker2013PUCs:Displays, Jorda2007TheInterfaces}. Leveraging \textit{PCT} technology to create passive, tangible keys opens up new possibilities for secure, convenient, and usable interactions. The term \textit{passive} refers to objects that function without embedded electronics or internal power sources.

Compared to conventional authentication methods, capacitive patterns offer several advantages. Passwords and PINs are flexible but lack physical embodiment and are vulnerable to shoulder surfing or observation attacks~\cite{Aviv2010SmudgeScreens}. Technologies like RFID and NFC do not inherently support dynamic or multi-stage inputs~\cite{Want2006AnTechnology, Haselsteiner2006SecurityWeaknesses}. Visible markers, such as QR codes, offer versatility in authentication contexts but can easily be copied or photographed~\cite{Tiwari2016AnTechnology}. Capacitive codes, in contrast, can remain visually hidden within a tangible's structure, making them more difficult to replicate and better suited for secure or privacy-sensitive applications. An observer might witness the user performing a pattern but cannot reproduce the exact input without physically possessing the tangible key. Additionally, capacitive methods are naturally resistant to common optical detection issues, such as lighting variations or occlusion, making them robust under diverse usage conditions.

Approaches such as CapCodes~\cite{gotzelmann_capcodes:_2016} demonstrated that 3D-printed conductive patterns can be used to create touch-detectable identifiers using tangibles. However, their suitability for secure authentication remains limited, as only a limited number of codes can be implemented. Unlike optical input methods such as QR codes, which can encode a wide variety of different configurations, capacitive systems cannot reliably distinguish complex static patterns due to hardware and sensing limitations~\cite{gotzelmann_capcodes:_2016, Zimmerman1995ApplyingInterfaces, Barrett2010Projected-capacitiveTechnology, Tiwari2016AnTechnology}. This constraint poses a key challenge for tangible authentication: enabling secure and expressive input on unmodified capacitive screens using fully passive objects.

One promising direction for overcoming this limitation is to move beyond static configurations and instead explore interaction patterns that unfold over time. By incorporating user interactions as part of the input, the applicability of passive tangibles on capacitive screens can be significantly expanded.

\vspace{2mm}
\textbf{Objective and Structure of the Paper}\\
This paper presents a novel 3D-printable tangible input system based on capacitive sensing and investigates its technical and interactive properties. Building upon the foundational concept of capacitive codes, it focuses on the geometric design of tangible keys, the robustness and accuracy of capacitive pattern detection on commodity touchscreens, and the security of these patterns in authentication and access control scenarios.

The aim is to examine how such interactions can facilitate secure input, leading to the central research question: 
\begin{quote}
\textit{How can interactions with 3D-printable, passive tangibles be designed to support reliable, and secure implicit Two-Factor Authentication on unmodified, commercially available touchscreens?}
\end{quote}

To address this question, a prototype, referred to as \textit{CapTokens}, was designed and developed. CapTokens are compact, 3D-printed capacitive keys that route the user’s touch through an embedded conductive path. The interaction is designed to be intuitive and robust, while allowing for variation in the internal path structure (see Section~\ref{sec:routing}) to increase security and personalization.

This system introduces a pattern-based input method that relies on user interaction to generate dynamic touch patterns. Rather than relying on freeform input, the tangible key enables guided interaction: its physical structure, defined by the placement of touch points and internal conductive paths, constrains and directs the capacitive signal along a predefined route. This allows users to perform a consistent, intentional, and secure input pattern. 
Such guided interaction makes it possible to combine physical possession (i.e., \textit{something you have}) with embodied knowledge of how to interact with the object (i.e., \textit{something you know})~\cite{Ometov2018Multi-factorSurvey, Marky2022NahAuthentication, Marky20203D-Auth:Items}. Together, these elements create an \textit{implicit} form of Two-Factor Authentication (\textit{2FA})\footnote{In this context, 'implicit' refers to the fact that the two authentication factors --- physical possession of the tangible and the knowledge of how to use it correctly --- are embedded in a single seamless interaction. Unlike conventional \textit{2FA} systems, users do not need to enter a second code or respond to a challenge; interacting with the object inherently satisfies both factors.}, without requiring active electronics or user configuration. The authentication process is embedded directly into the design and interaction with the object itself, offering an easier and seamless alternative to conventional \textit{MFA} approaches.

To support CapTokens in a practical and usable way, the system is designed to work with unmodified, commercially available capacitive touchscreens, such as those found in modern smartphones and tablets. The system does not require any changes to the touchscreen hardware or firmware. This ensures broad compatibility with existing devices and avoids the need for specialized sensing infrastructure. In addition, the tangible keys can be produced using consumer-grade 3D printers, ensuring both accessibility and repeatability. This approach avoids external dependencies or configuration steps while enabling secure, embodied interaction through a single, passive object. Furthermore, users can perform the interaction in a flexible and intuitive manner.

In contrast to capacitive codes, which primarily focused on identification, this paper repositions the concept within the domain of secure authentication. The goal is to extend its functionality through the design of guided interactions that support implicit \textit{2FA} on commodity capacitive screens.

This paper focuses on a prototypical implementation intended as a proof-of-concept. The evaluation focuses primarily on reliability and security aspects, while usability considerations are explored through an exploratory user study. Comprehensive evaluations involving specific use cases and multiple device types and extensive user studies are beyond the scope of this paper. All testing was conducted primarily on a single touchscreen device. A second device was used to confirm the consistency of signal detection through the conductive paths.

The specific contributions of this paper are:
\begin{itemize}
\item An iterative design and development process for capacitive tangibles with embedded conductive paths.
\item An Android-based pattern recognition and visualization tool for real-time interaction testing.
\item A routing algorithm for generating internal paths with enforced spacing and connection constraints.
\item An exploratory evaluation of detection reliability, and security potential as well as a user study to examine the fundamental applicability of the concept.
\end{itemize}

The remainder of this paper is structured as follows: First, Section~\ref{sec:theory} provides the technical background on capacitive sensing, tangible interfaces, and secure input mechanisms. Section~\ref{sec:stateOfTheArt} then reviews prior work on capacitive codes, tangible interaction, and physical authentication. Section~\ref{sec:approach} introduces the conceptual design of the CapTokens, including the coding scheme and the internal conductive path routing framework. This is followed by Section~\ref{sec:implementation}, which presents the design and development process, prototyping iterations, and the final implementation. Subsequently, Section~\ref{sec:eval} evaluates the prototype through technical testing and discusses implications, challenges, and potential improvements. Finally, Section~\ref{sec:conclusion} concludes the paper, highlights its limitations, and outlines directions for future research.

\section{Related Work} \label{sec:related_work}
In Sec.~\ref{sec:theory} we introduce technologies and approaches as well as their specific terms and abbreviations. Sec.~\ref{sec:stateOfTheArt} discusses the state of the art.

\subsection{Theoretical Background}\label{sec:theory}
CapTokens integrate principles from \textit{TUIs}, capacitive sensing, 3D printing, path routing, and secure interaction design. This section lays out the theoretical foundation necessary to understand the system's design constraints, capabilities, and implementation.

\subsubsection{Tangible Interaction and Touch-Based Input}\label{sec:tangible_interaction}
The field of Human Computer Interaction (\textit{HCI}) has undergone a significant evolution, from Command-Line Interfaces (\textit{CLIs}) to Graphical User Interfaces (\textit{GUIs}), and more recently, \textit{TUIs} emerged as an alternative form of input~\cite{Wigdor2011BraveGesture, Ishii1997TangibleAtoms, Yu2010EnablingPanels}. While \textit{GUIs} rely heavily on abstract visual representations and indirect manipulation via mouse and keyboard, \textit{TUIs} aim to extend digital interaction into the physical world by coupling computation with material form. They aim to make digital information graspable and manipulable, thereby enhancing cognitive and sensory engagement. The concept was formally introduced by Ishii and Ullmer in 1997, who proposed the \textit{Tangible Bits} vision as a means of bridging the gap between the abstract nature of digital information and the embodied understanding afforded by physical interaction~\cite{Ishii1997TangibleAtoms}. They argued that digital systems could be made more intuitive by giving physical form to digital information, thereby increasing interaction bandwidth and aligning more closely with human spatial reasoning.

Tangible interfaces have since been explored in a wide range of application domains, including education, scientific visualization, and creative work~\cite{Goble1994PassiveVisualization, Ullmer2000EmergingInterfaces}. These systems often leverage material properties, such as weight, texture, or shape, to reinforce mental models, improve memory retention, and foster collaboration~\cite{Higgins2012Multi-touchLearning}. Beyond functional advantages, the psychological and emotional dimensions of tangible interaction have also received attention: N\"{a}gele et al. argue that touchable artifacts can foster emotional connection to digital services even before any functionality is used~\cite{Nagele2020TouchingUse}. More generally, tangible systems have been shown to enhance user experience and support usability and engagement through embodied control, spatial metaphors, and social coordination~\cite{Hornecker2006GettingInteraction}.

Traditionally, \textit{TUIs} have been implemented using external sensing technologies such as optical tracking, RFID, or embedded microcontrollers to detect and identify physical objects~\cite{Ishii1997TangibleAtoms,Ullmer2000EmergingInterfaces}. However, the rise of capacitive touchscreen technology has opened new possibilities for passive \textit{TUIs} that do not require onboard electronics~\cite{Rekimoto2002SmartSkin:Surfaces}. Objects can now be distinguished based solely on their capacitive signature or their interaction pattern~\cite{gotzelmann_capcodes:_2016,Yu2011TUIC:Display}. This enables lightweight and scalable systems that are more accessible in terms of cost and complexity, motivating the development of CapTokens --- a passive, secure tangible input system that leverages concealed internal geometry and its interaction for authentication scenarios.

\subsubsection{Capacitive Sensing}\label{sec:capacitive_sensing}
To implement passive tangible interaction on capacitive touchscreen devices, an understanding of capacitive sensing principles is essential. The next section outlines the history of capacitive sensing, how these systems detect input, and the limitations they impose on physical object design.

Touchscreen input technologies have evolved significantly since their introduction in the 1970s. Early systems were predominantly resistive, relying on two flexible conductive layers separated by a small gap. When physical pressure was applied, typically using a stylus or finger, the layers made contact, and the point of intersection was registered as input~\cite{Walker2012ADisplay, Nam2021ReviewApproaches}. Due to their simplicity and low production cost, resistive touchscreens were widely adopted in ATMs, personal digital assistants (PDAs) such as the PalmPilot (1997), and early smartphones like those running Windows Mobile~\cite{Buxton2007SketchingDesign, Westerman1999HandSurface}.
In the early 2000s, surface capacitive technology emerged as an alternative. These systems use a transparent conductive coating on the screen surface that holds a uniform electrostatic field. When a finger touches the screen, a portion of the charge is transferred to the user, reducing the capacitance at that location. The touch controller calculates the coordinates based on the change in voltage at the screen's corners. Unlike resistive screens, surface capacitive touchscreens do not require pressure and offer better durability, though they are limited to single-point interaction and cannot be used with gloved hands or passive styluses. This technology was commonly used in public kiosks, point-of-sale terminals, and large touchscreen monitors, where limited accuracy and single-touch interaction were sufficient for the intended applications \cite{Walker2012ADisplay, Nam2021ReviewApproaches}.

A major breakthrough came with the introduction of \textit{PCT} technology. \textit{PCT} employs a matrix of transparent electrodes (mostly Indium tin oxide) embedded in either one or two physical layers for self-capacitance, or two intersecting layers for mutual capacitance, that are often arranged in an interlocking diamond-like grid. This enabled multi-touch input and higher sensitivity~\cite{Walker2012ADisplay, Nam2021ReviewApproaches}. 
In self-capacitance systems, each electrode's capacitance to ground is measured independently, which can lead to ambiguous inputs where 'ghost touches' can occur. In mutual capacitance systems, the capacitance between the transmit and receive electrode pairs is measured sequentially at each intersection. Each intersection thus acts as an individual capacitive sensor, measuring changes in the local electric field caused by a conductive object, such as a finger, to determine the exact touch location~\cite{Westerman1999HandSurface}. 
These changes occur through a physical effect known as \textit{capacitive coupling}, where a conductive object alters the local electric field between electrodes~\cite{Zimmerman1995ApplyingInterfaces, Grosse-Puppendahl2017FindingInteraction}. Popularized by devices such as the Apple iPhone in 2007, PCT quickly became the industry standard due to its responsiveness, durability, and support for complex gestures~\cite{Barrett2010Projected-capacitiveTechnology, Walker2012ADisplay}. Today, \textit{PCT} forms the technological foundation for most modern touchscreens and enables the use of passive \textit{TUIs}~\cite{Rekimoto2002SmartSkin:Surfaces}.

\vspace{2mm}
\textbf{Capacitive Bridging}\\
Nevertheless, capacitive sensing imposes several physical constraints on the design of tangible inputs. One critical issue is \textit{capacitive bridging}, which refers to electrical connections between conductive elements, not caused by user interaction but by internal connections or electrical interferences. When two conductive points are connected, either directly through physical contact of the connecting paths or indirectly by insufficient isolation or separation, their electric fields can interact. This results in grounding effects and the conductive points are detected, even without human contact~\cite{Voelker2013PUCs:Displays, Voelker2015PERCs:Displays}. It is important to mention that this effect can also be useful when untouched detection of tangibles is wanted, but is particularly problematic in \textit{TUIs}, where conductive points must be independently and reliably detected.

Preventing capacitive bridging requires maintaining a minimum distance between conductive paths, typically several millimeters, depending on factors such as the infill density of the insulating material. Without proper isolation along their full length, paths may form bridges internally, compromising the system's ability to distinguish between individual touch points. As a result, smart path design becomes essential: conductive traces must be laid out with consistent, sufficient separation  and isolation throughout the tangible structure. 

\vspace{2mm}
\textbf{Touchscreen-Based Encoding Constraints}\\
Capacitive consumer touchscreens impose several physical and technical constraints on the design of input objects. These include:
\begin{enumerate}
    \item Limited number of simultaneously detectable touch points, typically restricted to 5--20 concurrent contacts\footnote{While touch controllers could theoretically detect more touch points, practical limits (e.g., controller design, noise filtering) restrict most consumer devices to 5--20 concurrent touches.}~\cite{Yu2010EnablingPanels,gotzelmann_capcodes:_2016}.
    \item Minimum detectable contact area of 5 millimeters, as touch controllers are calibrated for human finger interaction~\cite{gotzelmann_capcodes:_2016, Walker2012ADisplay}.
    \item Necessary spatial separation between conductive points to avoid signal merging and false readings; this is largely defined by the device's \textit{electrode pitch} or resolution, which typically ranges from 4–7\,mm in consumer touchscreens~\cite{Cleary2020CapacitiveGuide, gotzelmann_capcodes:_2016}. This electrode pitch effectively determines the touchscreen’s resolution, with smaller pitches providing higher accuracy and finer touch detection.
    \item Isolation requirements and minimum distances between conductive pathways to avoid capacitive bridging, which can lead to unintended inputs.
\end{enumerate}

These interrelated constraints significantly reduce the potential code space and must be carefully considered when designing capacitive tangible input systems. While increasing the size of the tangible could enlarge the available encoding space, the spatial limitations imposed by the touch resolution still prevent the use of dense or arbitrary patterns. To address this, CapTokens supplement spatial encoding with a temporal component, as described in Section~\ref{sec:encoding}, allowing for more compact designs with higher entropy.

\subsubsection{Conductive 3D Printing and Modelling}\label{sec:printing_modelling}
Kreimeier et al.~\cite{kreimeier_evaluation_2018} evaluated several fabrication methods for capacitive markers, including 3D printing, laser cutting, and modeling with conductive clay. Their results showed that 3D printing produced the most reliable and consistent results, with no need for post-processing. The physical realization of CapTokens was achieved through dual-material 3D printing using Fused Deposition Modeling \textit{FDM}. In this process thermoplastic filament is heated and deposited layer by layer to form solid objects \cite{Gibson2015AdditiveManufacturing, ShemelyaC20133DSensors}. 

Two materials were used: a standard, non-conductive Polylactic Acid (\textit{PLA}) for the structural body, and conductive \textit{PLA} for the internal signal paths. \textit{PLA} is a biodegradable thermoplastic derived from renewable resources such as corn starch, commonly used in desktop 3D printing due to its ease of use and low warping behavior \cite{Gibson2015AdditiveManufacturing}. Conductive \textit{PLA}, typically a composite of standard PLA and carbon black, provides limited but sufficient electrical conductivity for capacitive touch interaction. In this paper, conductive \textit{PLA} from Proto-Pasta\footnote{\url{https://www.proto-pasta.com/products/conductive-pla}} was used, which has a volume resistivity in the range of $4.8\text{–}8.4~\Omega\text{cm}$, according to the manufacturer \cite{ProtoPlantInc.2024ProtopastaSheet}. While this is significantly higher than that of metallic conductors, it is adequate for short, embedded signal paths. This material choice imposes design constraints on path design and isolation that require careful routing to maintain reliable touch detection.

Although various strategies exist for embedding conductive elements into 3D-printed objects, such as manually inserting copper wires or designing internal channels to be filled after printing, these approaches typically require substantial manual post-processing. In contrast, dual-material 3D printing offers a low-effort, automated alternative that consistently produces robust and reliable results~\cite{Savage2014APipes, ShemelyaC20133DSensors}.

In order to create separate volumes for the signal routing and the main structure, a parametric modeling approach was employed. OpenSCAD\footnote{\url{https://openscad.org}}, a script-based Computer-aided design (\textit{CAD}) tool well-suited for programmatic geometry generation, served as the modeling environment. Boolean subtraction operations defined the conductive and insulating volumes by carving the routing paths out of the insulating body~\cite{gotzelmann_capcodes:_2016}. This enables independent material assignment during dual-material printing. The internal geometry was generated based on a voxelized design space, as discussed in the next section, allowing for discrete control over path layout and spacing constraints.

This fabrication approach allowed for a fully passive design with integrated signal routing, eliminating the need for post-processing or assembly of electronic components.

\subsubsection{Internal Path Routing Strategies}\label{sec:path_routing}
Internal routing of conductive paths in 3D-printed tangibles is a key challenge, particularly when spatial constraints and electrical isolation must be addressed. Several conceptual strategies are proposed to connect touch points on the top surface to corresponding locations on the bottom, including direct straight-line paths, Bézier curves, and voxel-based routing schemes. The choice of strategy influences path complexity, physical layout, and fabrication feasibility. For example, voxel-based approaches allow for algorithmic control and enforceable spacing constraints, whereas free-form curves offer greater design freedom but limit control over path behavior. This section introduces the conceptual basis for these approaches and lays the groundwork for the implementation discussed in Section~\ref{sec:implementation}.

\begin{figure}
    \centering
    \subfigure[]{\includegraphics[height=5cm]{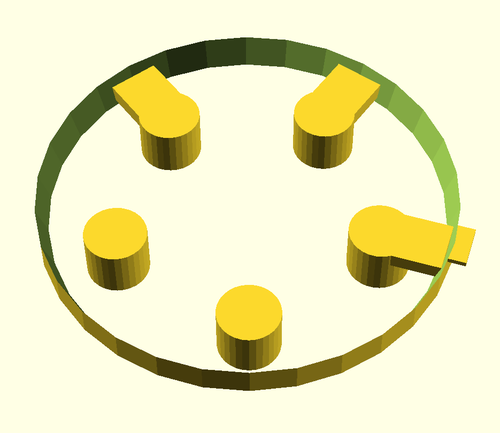}} 
    \subfigure[]{\includegraphics[height=5cm]{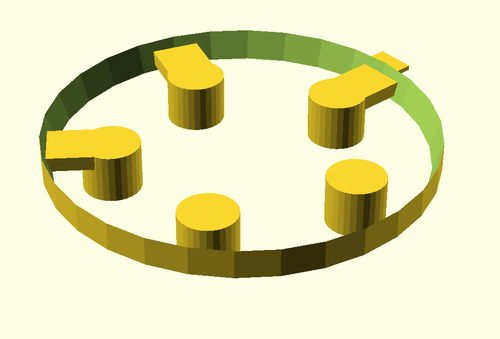}} 
    \caption{Straight cylindrical paths from top to bottom.}
    \label{fig:straight}
\end{figure}

\vspace{2mm}
\textbf{Straight Cylindrical Paths}\\
The simplest method involved connecting top and bottom points with straight cylindrical paths. This approach is computationally trivial and easy to model, but lacks flexibility and also reduces variability, which weakens the overall security of the code (see Figure~\ref{fig:straight}).

\vspace{2mm}
\textbf{Bézier Curves}\\
Bézier curves, widely used parametric curves defined by control points, allow smooth curvature between given points \cite{Farin2001CurvesGuide}. Each path consists of a start point, an endpoint, and a randomly generated offset control point. Specifically, the control point was positioned at half the key's height (\( z = \frac{\mathit{key\_height}}{2} \)), with a random horizontal offset (\(\mathit{x}\) and \(\mathit{y}\)) to introduce spatial variability. The parameter \( \mathit{key\_height} \) denotes the vertical extent of the key's voxel grid used for path routing.

\begin{figure}
    \centering
    \subfigure[]{\includegraphics[width=0.3\textwidth]{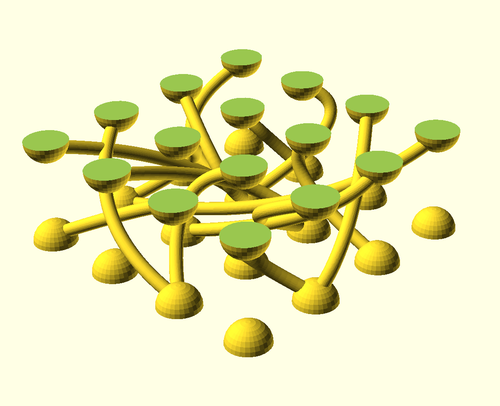}} 
    \subfigure[]{\includegraphics[width=0.3\textwidth]{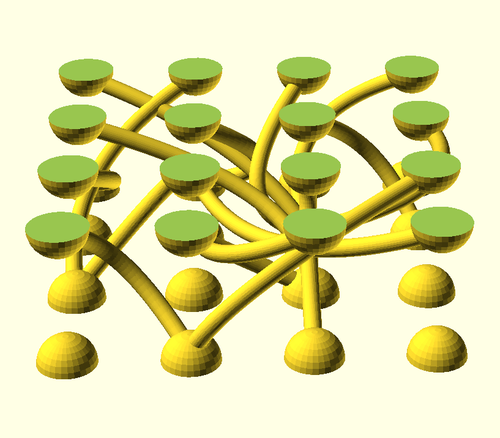}} 
    \subfigure[]{\includegraphics[width=0.3\textwidth]{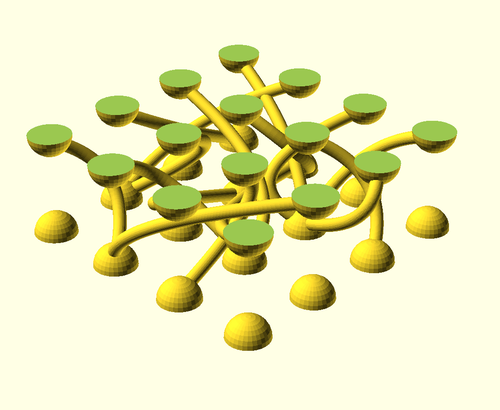}} 
    \caption{Bézier curves with three control points per path.}
    \label{fig:bezier-paths}
\end{figure}

Although Bézier paths (see Figure~\ref{fig:bezier-paths}) are visually more complex, the method lacks guarantees regarding path separation and often results in intersecting paths or disconnected points, particularly in dense configurations. These failures occur because the mid-height control points are assigned randomly and without consideration of the positions of other paths.

\begin{figure}
    \centering
    \subfigure[]{\includegraphics[width=0.3\textwidth]{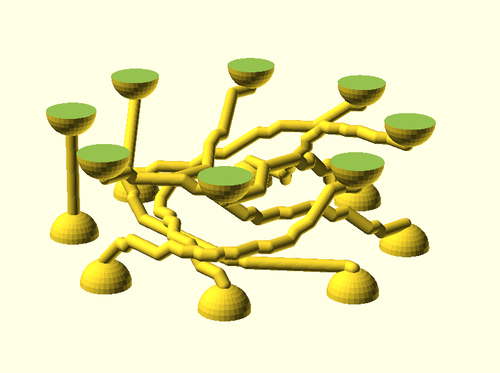}} 
    \subfigure[]{\includegraphics[width=0.3\textwidth]{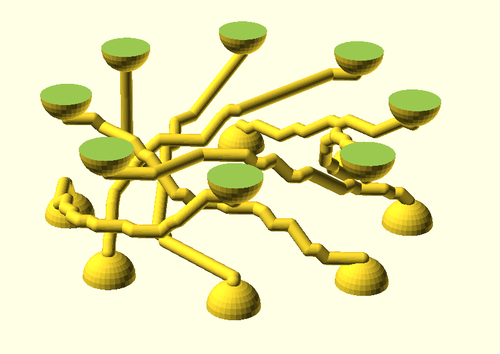}} 
    \subfigure[]{\includegraphics[width=0.3\textwidth]{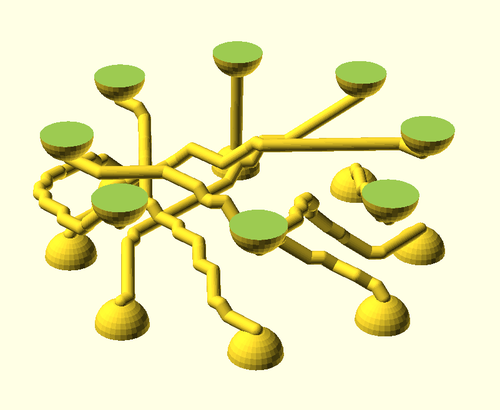}} 
    \caption{Voxel-based routing using A* algorithm.}
    \label{fig:voxel-astar}
\end{figure}

\vspace{2mm}
\textbf{Voxel-Based Path Routing with A* algorithm}\\
Voxel-based routing strategies model the internal volume of an object as a discrete 3D grid, enabling algorithmic path planning under spatial constraints \cite{Hart1968AFormalBasisHeuristic}. This approach treats the design space as a set of addressable units (voxels), making it possible to enforce minimum spacing between paths and optimize internal layouts, thereby reducing the necessary tangible size to a minimum. Compared to continuous strategies like Bézier curves, voxel-based routing offers precise control, making it especially suitable for compact designs requiring multiple conductive paths. As illustrated in Figure~\ref{fig:voxel-astar}, this approach provides reliable path planning without overlaps, even in dense configurations.

The comparison highlights why voxel-based A* routing was ultimately selected as the foundation of the CapToken architecture.

\subsubsection{CapTokens Encoding and Secure Interaction Design}\label{sec:encoding}
In secure interaction contexts, physical objects offer unique advantages. Unlike visible screen-based gestures or typed passwords, tangible inputs can conceal secrets within their form, structure, or mode of interaction~\cite{Marky20203D-Auth:Items, Aviv2010SmudgeScreens}. CapTokens build on this principle by encoding input patterns through internal geometry. This approach enables a form of secure authentication that is both hidden and physically embedded in the object’s design.

\vspace{2mm}
\textbf{Touch-Based Pattern Encoding with Internal Geometry}\\
CapTokens transform the internal structure of a tangible into an input mechanism. Each key contains conductive paths that guide a user’s finger from a designated entry point on the top surface to one exit point on the bottom, which interface with a capacitive touchscreen. 

\vspace{2mm}
\textbf{Spatiotemporal Pattern Construction}\\
This guided movement generates a specific sequence of touch events, converting the object's spatial configuration into a temporal input pattern. CapTokens encode input not only through the location of touch points but also through their activation order. The resulting sequence is shaped by both the physical routing of internal paths and the user’s gesture, effectively combining spatial and temporal dimensions. This fusion expands the input space and increases pattern complexity, offering enhanced expressiveness for secure interaction.

\vspace{2mm}
\textbf{Pattern Recording and Normalization}\\
To ensure robustness against user variability, touch sequences are recorded as time-stamped coordinate data. An application can process this input by filtering jitter, abstracting minor position offsets, and normalizing the touch pattern to produce a generalized, comparable form for storage and verification~\cite{Wobbrock2007GesturesPrototypes}.

\vspace{2mm}
\textbf{Security Aspects}\\
By embedding the interaction logic directly into the physical structure, CapTokens enable a passive, compact, and concealed input mechanism that resists observation attacks and naturally combines possession and interaction into a seamless, implicit \textit{2FA} system~\cite{Marky20203D-Auth:Items, Aviv2010SmudgeScreens}. A broader comparison to related secure input systems is provided in Sections~\ref{subsec:recognition_systems} and \ref{subsec:security-physical}. The technical implementation of pattern capture, processing, and verification is described in Section~\ref{sec:android-app}.

This concludes the conceptual foundation of CapTokens encoding and secure interaction design. Section~\ref{sec:stateOfTheArt} contextualizes this work within existing research on tangible interfaces, capacitive sensing, and secure input mechanisms.

\subsection{State of the Art}\label{sec:stateOfTheArt}
This subsection reviews prior research that informs the design and implementation of CapTokens. It draws from four key areas: tangible interaction, capacitive sensing technologies, pattern recognition, and secure input using physical artifacts. By synthesizing insights from these domains, CapTokens are located within the broader landscape of passive tangible interfaces and highlight their unique approach, leveraging internal geometry for secure, electronics-free input on capacitive touchscreens.

CapTokens build on earlier work on capacitive codes (CapCodes) developed by G\"{o}tzelmann and Schneider~\cite{gotzelmann_capcodes:_2016}, which demonstrated the feasibility of encoding information through internal conductive structures for passive touchscreen interaction. Beyond this approach, numerous methods have been proposed for embedding information into tangible objects, ranging from optical encoding schemes such as fiducial markers~\cite{Kaltenbrunner2007ReacTIVision:Interaction, Fiala2005ARTagTechniques} to active identification systems using RFID~\cite{Want2006AnTechnology, Olwal2008SurfaceFusion:Interfaces}. These diverse approaches illustrate the broad design space for linking physical form to digital recognition.

In contrast to these earlier systems, CapTokens offer a novel integration of spatiotemporal pattern encoding within a fully 3D-printed tangible object. By routing conductive paths through the interior structure, it enables touch-based input sequences to be generated through interaction alone. This approach supports robust authentication while avoiding the need for active components, external sensors, or visible markers --- distinguishing it from both optical and electronic tagging methods.

\subsubsection{Tangible Interaction Systems}\label{sec:tangible_systems}
\textit{TUIs} have been proposed as a means to bridge digital and physical interaction by making information directly manipulable through physical artifacts~\cite{Ishii1997TangibleAtoms}. Beyond functional benefits, \textit{TUIs} can also foster emotional engagement and strengthen cognitive models, as shown by N\"{a}gele et al.~\cite{Nagele2020TouchingUse}, who demonstrated that touchable artifacts can evoke emotional connections even before their functionality is accessed.

Various systems have explored the use of tangible tokens for input, personalization, authentication, or leveraging the material properties of physical objects to support memory, recognition, and emotional attachment. For instance, Jordà et al. presented reacTable, a tabletop Tangible User Interface for live music performances~\cite{Jorda2007TheInterfaces}. Schmitz et al. proposed Flexibles, deformable tangibles with various interaction possibilities like squeezing or bending~\cite{Schmitz2017Flexibles:Touchscreens}. Mazalek introduced an acoustic sensing method, using ultrasound waves~\cite{Mazalek2005MediaSpaces}, whereas Patten uses electromagnetic field sensing~\cite{Patten1999Sensetable:Interfaces}. This highlights the wide range of approaches for detecting tangible objects, each offering distinct advantages and limitations.

CapTokens rely on passive detection rather than external sensing technologies. Building on the importance of physical interaction, the following section reviews the sensing technologies and interactions that enable tangible objects to be detected on capacitive surfaces.

\subsubsection{Capacitive Touch Sensing for Tangible Input}\label{subsec:sensing}
Capacitive sensing has been widely explored as a foundation for tangible interaction. Early systems such as SmartSkin~\cite{Rekimoto2002SmartSkin:Surfaces} demonstrated how capacitive fields can be used to track fingers and objects on interactive surfaces. Later work, such as Touché~\cite{Sato2012Touche:Objects}, introduced swept-frequency capacitive sensing. This technique enabled the detection of more complex gestures and object interactions by distinguishing between different materials and shapes. It also leveraged machine learning for accurate recognition.

CapWidgets~\cite{Kratz2011CapWidgets:Devices} presented passive tangible controls such as knobs and sliders for capacitive touchscreens. These widgets simulate fixed touch point arrangements on their underside, which are recognized when touched by a user. While not reliant on active electronics, CapWidgets emphasize physical affordances and recognition via geometric touch patterns, enabling richer tangible interaction on mobile touchscreen devices. CapStones~\cite{Chan2012CapStonesScreens}, the first of two systems presented, extended the concept of capacitive tangibles to modular, stackable components. Each block in a stack transmits information downward using conductive interconnects, allowing the touchscreen to sense the configuration and identity of the entire stack. ZebraWidgets, the second system, supported multi-block assemblies and enabled input elements such as stackable sliders and rotary dials using zebra rubber --- a high-resolution elastomeric conductor capable of transmitting touch signals vertically. Yu~\cite{Yu2010EnablingPanels, Yu2011TUIC:Display} early introduced techniques for embedding passive conductive patterns into objects to guide user interaction on capacitive surfaces. CapCodes~\cite{gotzelmann_capcodes:_2016} introduced a method for encoding identification data in passive tangibles through internal conductive routing. Rather than relying on stacking configurations, CapCodes used embedded paths to activate predefined patterns on capacitive screens.

Together, these systems demonstrate the growing capability of capacitive sensing for recognizing rich object configurations, gestures, and structural codes. CapTokens build on these foundations by combining capacitive sensing with internal path routing and interaction logic, enabling the encoding of both spatiotemporal information through purely passive, 3D-printed structures. Unlike earlier approaches that focused primarily on static object recognition, CapTokens introduce sequential, gesture-driven input.

\subsubsection{Code-Based and Pattern Recognition Systems}\label{subsec:recognition_systems}
\textbf{Static Spatial Code Systems}\\
Many systems have explored encoding information into physical artifacts through static spatial codes. Optical recognition methods, such as QR codes~\cite{Tiwari2016AnTechnology} and fiducial markers~\cite{Jorda2007TheInterfaces, Kaltenbrunner2007ReacTIVision:Interaction, Fiala2005ARTagTechniques}, rely on visible, high-contrast patterns. These systems offer large code spaces and high recognition accuracy, but depend on controlled lighting, line of sight, and often limit the visual design of objects. Infrared-based systems~\cite{Dogan2022InfraredTags:Tools} share similar limitations and usually require external tracking hardware. TUIC~\cite{Yu2011TUIC:Display} introduced a method for encoding identities on capacitive touchscreens using spatial arrangements of conductive points, still fundamentally a static spatial system in its passive mode.

\vspace{2mm}
\textbf{Temporal and Gesture-Based Systems}\\
In contrast, temporal systems encode information through movement or interaction over time. Gesture-based authentication systems, such as Android's pattern lock~\cite{Andriotis2014ComplexityMethod}, use visible touch gestures to encode input sequences. While familiar and easy to use, these systems are vulnerable to observation attacks like shoulder surfing or smudge analysis, since the input path may be visible both during and after input~\cite{Aviv2010SmudgeScreens}. TUIC's frequency-based methods enable more compact tags and dynamic encoding capabilities but rely on active circuits to simulate temporal sequences via touch modulation.

\vspace{2mm}
\textbf{Embedded Encoding}\\
CapTokens differ from both spatial and temporal approaches by embedding spatiotemporal information directly into the physical geometry of passive tangibles. While an observer may see the user’s external gesture, the internal routing of the conductive path transforms the resulting touch sequence in a way that is not visually accessible. This allows for dynamic input encoding without the need for batteries, active components, or line-of-sight constraints, providing a compact, robust alternative for secure interaction on capacitive surfaces.

\subsubsection{Security and Physical Authentication}\label{subsec:security-physical}
Physical artifacts have long been explored as secure input mechanisms for authentication. RFID- or NFC-based systems enable possession-based authentication through proximity detection~\cite{Want2006AnTechnology, Haselsteiner2006SecurityWeaknesses}. Like a mechanical key, these systems grant access based on physical possession alone. For instance, RFID tags can be embedded in objects such as membership cards to verify identity without user input, but they represent only a single factor (\textit{what the user possesses}). Smart cards can support \textit{MFA} when combined with a PIN or biometric input. Nevertheless, in many deployments, they function primarily as possession-based tokens, similar to RFID systems, unless explicitly configured to require additional user verification~\cite{Chandramouli2012DeterminingCases}.

CapTokens address these challenges through implicit \textit{2FA}, combining \textit{ownership} (the tangible key) with \textit{knowledge} (the interaction pattern)~\cite{Ometov2018Multi-factorSurvey}. Explicit \textit{2FA} methods, such as entering a one-time password or responding to a second challenge, while secure, are often criticized for imposing additional cognitive and interaction overhead on users~\cite{Marky2022NahAuthentication}. 

Its use of spatiotemporal touch patterns in a passive medium relates conceptually to Vu and Gruteser’s Personal Touch-Identification Tokens~\cite{Vu2013PersonalTokens}, which explored wearable capacitive rings for user identification through touch. While their approach relied on modulating electrical signals for short bit transmissions, it still required active components and careful timing control. Similarly, TUIC~\cite{Yu2011TUIC:Display} introduced a hybrid object recognition system for capacitive screens, supporting tangible interaction through spatial tags and active frequency modulation. While TUIC demonstrated the feasibility of embedding identifiers and gestures into physical objects using both passive and active elements, it relied on battery-powered circuits for dynamic encoding. Passive technology, however, offers advantages in certain areas of application where electronics or batteries are not permitted, or are permitted only under significant restrictions—such as in hospitals or security facilities.

\vspace{2mm}
\textbf{Inspiration from Encoding Systems}\label{subsec:inspiration}\\
An important approach that inspired the interaction design space of CapTokens and its potential use as \textit{2FA} is 3D-Auth~\cite{Marky20203D-Auth:Items}, which introduced customizable 3D-printed objects as \textit{2FA} tokens. Their system defines an interaction space with five categories, which resulted from an expert design study: touch, arrangement, assembly, configuration, and augmentation. These categories allow users to modify the capacitive activation of touch points through mechanical or configurational manipulation. 
While 3D-Auth demonstrated the usability of each interaction type through user studies, CapTokens differ in focus: Instead of relying on external reconfiguration or modular assembly, CapTokens encode the complete authentication sequence as a spatiotemporal pattern within a single passive object. This pattern is realized solely through internal conductive routing and traced by the user on an unmodified touchscreen. There are no movable parts, activation steps, or configuration requirements. This makes the interaction simpler, more robust, and less prone to user error. Furthermore, the reliance on a predefined movement sequence adds a temporal component absent from 3D-Auth, resulting in a significantly larger and more resilient password space without compromising usability.

CapCodes served as a direct technical foundation for CapTokens' internal path routing using passive conductive geometries. TUIC also informed the design of CapTokens by demonstrating how temporal variation in contact events could dramatically increase the number of distinguishable input codes on capacitive screens. Whereas most prior systems relied solely on static spatial arrangements, TUIC pioneered the idea of adding time as a coding dimension. 
MechSense~\cite{Alalawi2023MechSense:Mechanisms} and ZebraWidgets~\cite{Chan2012CapStonesScreens} inspired CapTokens' early combination lock concept, where multiple tangible objects were stacked or rotated to produce a sequence of touch patterns. 

Finally, the conceptual structure of CapTokens was also influenced by a historical mechanical encoding system --- the Enigma machine~\cite{Singh2001GeheimeInternet}. Invented by engineer Arthur Scherbius in the years after World War I, Enigma used a configurable arrangement of rotors with concealed internal wiring to route electrical signals through multiple transformation stages. This approach resembles how CapTokens route touch input through embedded conductive paths embedded within a single passive tangible, thereby transforming intuitive user interactions into an obfuscated touch sequence.

The following section establishes the theoretical foundation of CapTokens, describing the spatiotemporal interaction model and the internal conductive routing framework that form the basis of the system architecture.

\section{Approach}\label{sec:approach}
This section outlines the theoretical foundation and architectural design principles underlying the CapTokens system. It establishes the conceptual coding scheme and the spatiotemporal constraints required for secure tangible interaction. Following this, the mathematical framework for internal path routing is introduced, defining how physical touch signals are mapped onto capacitive surfaces.

\subsection{Capacitive Coding Scheme}\label{sec:coding}
The fundamental principle of the CapTokens approach relies on translating physical, continuous user interactions into a discrete series of touch events using completely passive geometries. 

\subsubsection{Theoretical Constraints and Technical Challenges}
Designing a coding scheme based on conductive touch points poses several challenges, particularly due to the systemic limitations of commodity capacitive touchscreen technology. Panels operate on localized capacitance changes, requiring each terminal contact pad to maintain a minimum physical surface area (typically $\geq$ 5\,mm) to avoid being discarded by the hardware's native noise-filtering algorithms. 

Furthermore, strict spatial boundary thresholds dictate that adjacent contact points must maintain a minimum distance to prevent the touchscreen controller from merging separate signals into a single centroid. Additionally, operating system limits on many commercial mobile devices restrict the maximum number of concurrent registered touch inputs. These physical and hardware-level constraints necessitate an alternative to high-density static codes, prompting a multi-dimensional approach that leverages both spatial layout and temporal execution.

\subsubsection{Interaction Paradigm}
To bypass the restrictive tracking bounds of concurrent multi-touch hardware while maximizing security entropy, the interaction paradigm shifts from static multi-point patterns toward an interactive sequence executed via a unified physical object. 

Under this paradigm, the system evaluates an authentication token along two distinct axes:
\begin{itemize}
    \item \textbf{Spatial Domain:} The internal physical routing maps an intuitive external input path to an altered, non-linear sequence of output contact points on the capacitive surface.
    \item \textbf{Temporal Domain:} The system evaluates the temporal intervals between consecutive contact events, constructing a temporal profile that is subsequently compared against a stored master pattern.
\end{itemize}
Consequently, a security "key combination" is no longer defined as a physical composition of stacked components, but as an interactive input sequence ($P, T$) encoded into the internal conductive architecture of a single passive tangible.

\subsection{Internal Conductive Path Routing}\label{sec:routing}
To bridge the spatial gap between the user's interaction surface and the target capacitive layer, the tangible interior must contain isolated conductive channels. The mathematical generation of these paths is modeled as a discrete pathfinding problem within a bounded three-dimensional volume, solved via a heuristic search framework.

The routing of internal conductive paths must satisfy several formal spatial constraints to ensure reliable capacitive sensing:
\begin{itemize}
    \item A structural safety distance must be maintained between all conductive elements to avoid capacitive bridging, which leads to unintended cross-activation of touch inputs.
    \item No conductive path may branch or connect more than two contact pads on the bottom, as multi-point routing inherently causes parasitic capacitive coupling.
    \item All paths must remain completely enclosed within the insulating shell of the tangible structure to ensure electrical isolation from the external environment.
\end{itemize}

\subsubsection{Algorithmic Framework and Voxel Discretization}
To evaluate path trajectories deterministically, the internal volume of the tangible is discretized into a bounded 3D voxel matrix representing valid configuration space. For each desired input-to-output mapping, an optimal path must be computed through unoccupied voxel elements. The routing engine utilizes the $A^*$ search algorithm, which evaluates candidate steps by minimizing a combined cost function:
\[ f(n) = g(n) + h(n) \]
where $g(n)$ represents the exact cost accumulated from the starting node to the current voxel $n$, and $h(n)$ is the heuristic estimate of the distance remaining to the target coordinate. 

Compared to randomized or spline-based routing methodologies, $A^*$ offers an optimal balance between efficiency and structural determinism. The algorithm enforces structural isolation by dynamically updating the voxel occupancy map. Once a path is successfully resolved, its constituent voxels, along with a predefined geometric buffer zone, are marked as obstructed. This incremental blocking strategy prevents path collisions, eliminates the risk of short-circuits, and ensures that all internal channels remain hidden and secure within the compact geometry of the object.

\subsubsection{Geometric Parameter Constraints}\label{subsec:geo_parameters}
\begin{figure}[h]
    \centering
    \subfigure[]{\includegraphics[height=5cm]{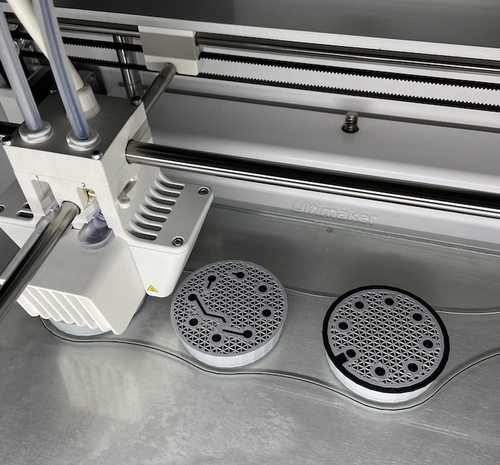}} 
    \subfigure[]{\includegraphics[height=5cm]{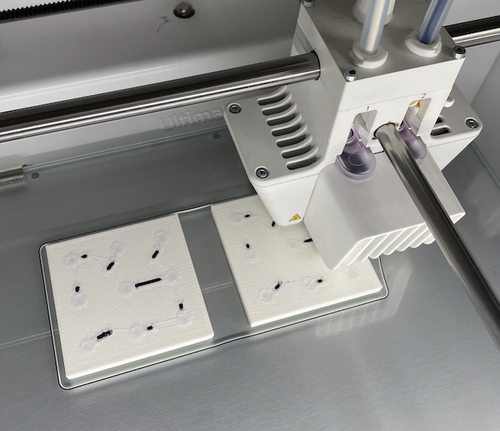}} 
    \caption{A minimum tube width of 1.5\,mm must be provided to avoid signal fragmentation.}
    \label{fig:thin-tubes}
\end{figure}

Based on empirical testing constraints and capacitive transmission limits, the following formal geometric thresholds are established for the internal architecture:
\begin{itemize}
    \item Minimum conductive path width: \textbf{1.5\,mm}
    \item Minimum isolation spacing between adjacent conductive elements: \textbf{6\,mm}
\end{itemize}
The minimum tube width of 1.5\,mm represents the boundary condition required to ensure continuous capacitive signal propagation without structural breaks (see Figure~\ref{fig:thin-tubes}). Conversely, the strict 6\,mm isolation spacing is required to minimize unintended capacitive interference or bridging effects between adjacent routing channels in densely packed configurations.

The following section describes the design and implementation of CapTokens, detailing how internal path generation, material fabrication, and touch-based pattern recognition were realized to support secure, passive interaction on unmodified commodity touchscreen devices.

\section{Implementation and Fabrication}\label{sec:implementation}
This section details the programmatic pipeline, fabrication mechanics, and the iterative engineering evolution of the CapTokens system, informed by the feasibility study described in Section~4.2.

\subsection{Iterative Hardware Prototyping and Evolution}\label{subsec:iterative-evolution}
The technical approach of the CapTokens prototypes was based on the structural parameters defined by CapCodes~\cite{gotzelmann_capcodes:_2016}, which specified a conservative minimum clearance of 5 mm and an isolation distance of 5 mm. To explore the boundaries of this design space, several architectural interaction strategies were iteratively fabricated.

The initial physical prototype focused on static, composite capacitive profiles. These configurations relied on stacking multiple printed modules vertically, utilizing straight internal cylinders to bridge terminal contacts from the top surface to the touchscreen. An exploratory testing revealed that this static composition provided insufficient code space expansion and resulted in severe contact degradation across layered boundaries.

To augment input expressiveness, a subsequent iteration integrated a mechanical combination lock metaphor inspired by MechSense~\cite{Alalawi2023MechSense:Mechanisms} and 3D-Auth~\cite{Marky20203D-Auth:Items}. This paradigm introduced rotating multi-layered segments around a central axis, where a continuous conductive top ring routed capacitive signals to changing contact pads on the bottom face depending on the rotational alignment. To safeguard user orientation, a small physical alignment notch was introduced. Empirical testing proved that maintaining continuous electrical continuity and reliable touch-release states across moving layers was highly unstable during active rotation.

To minimize user interaction complexity, a time-multiplexed conductive slider mechanism was explored, inspired by ZebraWidgets~\cite{Chan2012CapStonesScreens}. This architecture shifted a compact conductive top slider across a larger, stationary base plate. However, this multi-component architecture also suffered from excessive signal attenuation and alignment-sensitive detection failures during operation.

\begin{figure}[h]
    \centering
    \subfigure[]{\includegraphics[height=5cm]{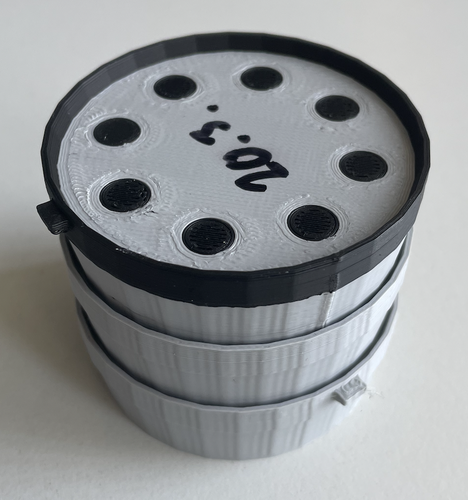}} 
    \subfigure[]{\includegraphics[height=5cm]{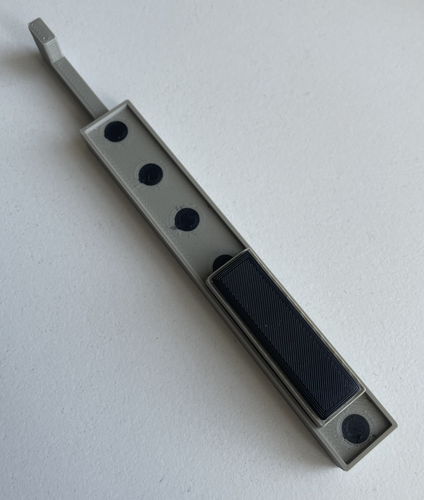}} 
    \subfigure[]{\includegraphics[height=5cm]{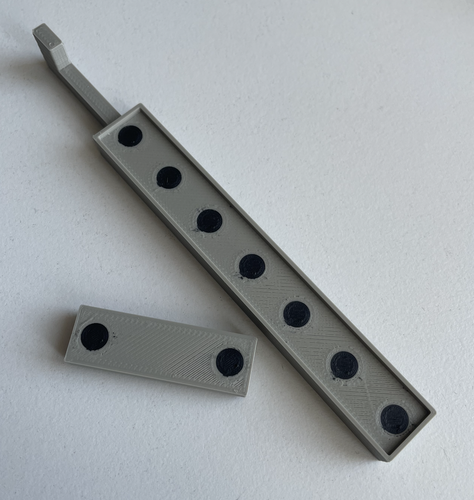}} 
    \caption{Combination lock approach with 3 tangibles in predefined positions (a). Conductive slider with top and bottom element (b, c).}
    \label{fig:combinationAndSlider}
\end{figure}

Ultimately, the mechanical tolerances, contact degradation, and signal fragmentation caused by multi-part configurations led to the abandonment of stacked layouts in favor of a monolithic, single-object configuration tracking sequential traces.

\subsection{Feasibility Study and Production-Loop Feedback}\label{sec:feasibility-study}
To validate the structural viability of the proposed designs before entering automated path routing, a technical feasibility study was conducted. The primary objective was to establish an empirical feedback loop where fabrication constraints directly informed and altered the manufacturing process.

To systematically isolate integration and printing faults during this feasibility phase, a series of engineering diagnostics was performed:
\begin{itemize}
    \item \textbf{Terminal Maximization:} Varying geometry widths were printed to maximize surface contact centroids on the capacitive target panel.
    \item \textbf{Interlocking Topographies (The LEGO Paradigm):} To stabilize multi-layer friction in early stacked designs, a LEGO-like interlocking mechanism featuring protruding conductive points on the lower layers and matching indented sockets on the upper layers was engineered. The feasibility analysis revealed that the concave indentation features required internal printing support structures. The mechanical removal of these supports consistently fractured or degraded the conductive core filament, reducing electrical reliability. Consequently, the interlocking design was abandoned for multi-layer connections. However, the production feedback loop preserved the protruding top points as an independent feature, which was reintegrated into the final single-object design to provide tactile guidance for visually impaired operations.
    \item \textbf{Continuity Verification:} Strict closed-circuit validation was performed using a digital multimeter to measure standalone path resistance, confirming the conductivity of the internal $A^*$ polyline channels.
    \item \textbf{Cross-Platform Validation:} Execution was validated on another commodity tablet to rule out application-side runtime anomalies and to ensure generalizability.
\end{itemize}
The insights generated from this feasibility study directly shaped the final single-object architecture, shifting the routing focus toward ensuring sufficient internal spacing parameters and robust path widths to secure manufacturing stability.

\subsection{3D Printing Process and Material Cost Analysis}\label{sec:printing-process}
The single-object tangibles were algorithmically modeled using OpenSCAD, a script-based CAD engine enabling parametric control over structural variables such as overall height, footprint radius, and internal path spacing. The conductive routing paths were modeled as complementary negative volumes within the primary insulating shell, ensuring absolute material separation.

The programmatic design pipeline was executed via an external Python script (version 3.12.7). The script reads the voxelized volume constraints of the OpenSCAD shell, computes the collision-free polyline paths utilizing the $A^*$ search algorithm, and exports the resulting discrete 3D path coordinates which are then inserted into the OpenSCAD script. 

\begin{figure}[h]
    \centering
    \subfigure[A* routing architecture in Python.]{\includegraphics[height=5cm]{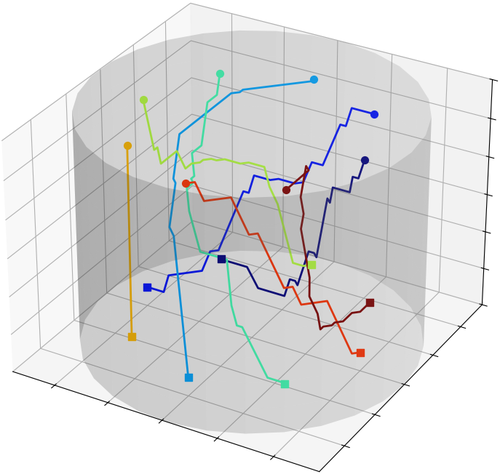}} 
    \subfigure[Complementary structural material assignment.]{\includegraphics[height=5cm]{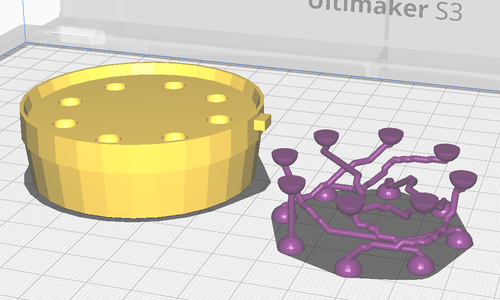}} 
    \caption{The programmatic pipeline: Voxel-based 3D pathfinding visualization (left) and the resulting dual-material complementary output (right).}
    \label{fig:programmatic-pipeline}
\end{figure}

Fabrication was executed via a multi-material 3D printing architecture utilizing two distinct filaments:
\begin{itemize}
    \item \textbf{Insulating Core:} BASF Ultrafuse Pro1 PLA (2.85\,mm diameter)
    \item \textbf{Conductive Core:} Protopasta Composite Conductive PLA (2.85\,mm diameter)
\end{itemize}

To maintain version control and structural traceability across iterative print generations, each artifact was labeled with its exact fabrication date or assigned a unique material color representation.

\begin{figure}[h]
    \centering
    \subfigure[]{\includegraphics[height=7cm]{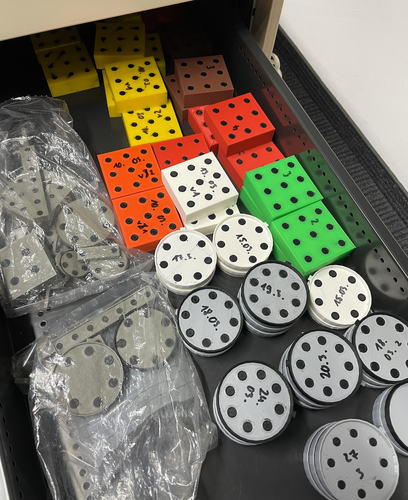}} 
    \subfigure[]{\includegraphics[height=7cm]{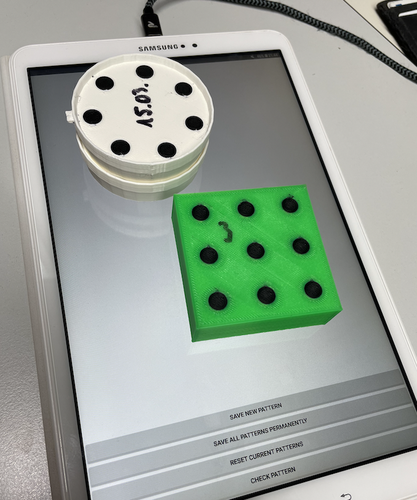}} 
    \caption{Labeled tangibles to ensure traceability between design versions.}
    \label{fig:labeled}
\end{figure}

On average, a standard single-object CapToken required approximately 12\,g of insulating PLA and 4\,g of conductive PLA filament. The cost per unit is approximately 1.12\euro, as shown in Table~\ref{tab:material-cost}.

\begin{table}[!htb]
    \caption{Filament mass consumption and manufacturing cost metrics per CapToken.}
    \centering
    \renewcommand{\arraystretch}{1.2}
    \begin{tabular}{lccc}
        \hline
        \textbf{Material Class} & \textbf{Mass [g]} & \textbf{Unit Price [\euro/kg]} & \textbf{Calculated Cost [\euro]} \\ \hline
        Standard Insulating PLA      & 12               & 47                     & 0.56              \\
        Conductive Composite PLA    & 4                & 140                    & 0.56              \\ \hline
        \textbf{Total Artifact Cost} & \textbf{16}      & -                      & \textbf{1.12}     \\ \hline
    \end{tabular}
    \label{tab:material-cost}
\end{table}

\subsection{Android Application Architecture}\label{sec:android-app}
To visualize, capture, and process the generated patterns, a dedicated Android application was developed. The software runtime handles real-time capacitive coordinate mapping, pattern normalization, and localized data persistence, completely eliminating the need for external network infrastructures during secure authentication trials. 
Commodity touchscreen devices exhibit touch interface sampling rates bounded between 60\,Hz and 120\,Hz. To filter out low-level hardware noise without reducing temporal resolution, the software integrates a spatial debouncing filter that suppresses redundant coordinate jitter below a threshold of $\Delta d < 5$\,mm, optimizing algorithm performance during active tracking.

The following section presents a quantitative evaluation of the CapTokens system, assessing its reliability, security properties, and performance under controlled experimental conditions.

\section{Evaluation}\label{sec:eval}
To formally validate the performance and security of the finalized CapTokens system, a quantitative technical evaluation was conducted (see~\ref{sec:technicalEvaluation}). To investigate the applicability and interaction with the tangible objects, an exploratory user study was conducted (see~\ref{sec:user-study}).

\subsection{Technical Evaluation} \label{sec:technicalEvaluation}
\subsubsection{Evaluation Methodology and Experimental Setup}\label{ch:evaluation-metrics}
The operational architecture relies on a single CapToken placed directly onto the capacitive screen interface. When an operator interacts with a specific access pad on the token's top surface, the capacitive charge is propagated through the algorithmically hidden internal polyline path directly to the target pad on the bottom, registering a discrete touch event. Executed sequentially, this interaction trajectory yields a secure input encoding both spatial positions and precise timestamp vectors, establishing a passive framework for implicit multi-factor authentication.

\subsubsection{Hypotheses}
The statistical evaluation is structured around three core hypothesis pairs. To ensure statistical significance given binary interaction outcomes, the alternative hypotheses account for structural sequence integrity metrics (total detected touch points and sequence length $k$) rather than relying purely on global acceptance states:
\begin{itemize}
    \item Do legitimate pattern inputs executed under standard operational conditions yield a reliable authentication success rate? \\
    $\mathbf{Hypothesis~{H^1}_0}$: Correct key inputs are not reliably ($\leq95\%$ accuracy) recognized as valid keys.
    
    \item Are incorrect pattern inputs reliably rejected, maintaining a valid rejection rate ($\geq95\%$) and bounding a reliable false acceptance rate? \\
    $\mathbf{Hypothesis~{H^2}_0}$: Mismatching key inputs are not reliably ($\leq95\%$ accuracy) rejected as invalid keys.
    
    \item Do high-velocity inputs result in localized coordinate drops due to touchscreen hardware sampling limitations, while individual registered touch segments remain statistically detectable? \\
    $\mathbf{Hypothesis~{H^3}_0}$: Variations in input velocity during execution have no significant impact on coordinate touch point registration metrics.
\end{itemize}

\subsubsection{Apparatus and Materials}
The physical interaction element consisted of a single 3D-printed CapToken tangible featuring an internal conductive architecture. The geometric layout mirrors a traditional 9-point Android unlock grid, configured with a 7-point physical path containing one unrouted dummy pad. This design requires a strict sequence length of $k=6$ touch points for all valid authentication trials.

All trials were performed on a Samsung Galaxy Tab A (2016, SM-T580N, 10.1-inch capacitive touchscreen, Android 8.1).

\subsubsection{Procedure}
The experimental evaluation followed a strict three-phase expert-operator protocol to systematically evaluate system behavior under varying operational stress profiles:
\begin{enumerate}
    \item \textbf{Baseline Assessment (Block A):} The operator executed 100 consecutive authentication trials at a uniform, steady pace. The trials were performed across various screen positions and rotational angles to verify the spatial translation invariance of the tracking algorithm.
    \item \textbf{Security and False Acceptance Simulation (Block B):} The operator executed 100 completely randomized, structurally incorrect spatial paths to simulate non-adaptive brute-force guessing attacks and evaluate the application's sequential error-lockout handling.
    \item \textbf{Gestural Velocity Stress Testing (Block C):} The operator performed 50 trials tracing the pattern at maximum physical speed to determine the limits of touchscreen coordinate sampling and map out structural high-velocity constraints.
\end{enumerate}

\subsubsection{Design Observations During Prototyping}\label{sec:pilot-study}
During iterative development, two interaction constraints of the prototype became apparent. These are reported as design considerations and are not based on a formal study:
\begin{itemize}
    \item \textbf{Feedback Occlusion:} While the accompanying Android software registered capacitive traces in real time, the opaque tangible covers the underlying display visualization. Users therefore cannot see whether an input has been registered, which indicates a need for auditory or other display-independent confirmation feedback.
    \item \textbf{Alignment Ambiguity:} Because the spatial matching engine normalizes coordinates based on relative vector paths rather than absolute screen orientation, the rotational alignment of the key does not impact success. This is not apparent from the interface, as the display provides no alignment framing, which may lead to unnecessary repositioning.
\end{itemize}
Furthermore, structural analysis of early print models exposed significant fabrication dependencies. Conductive tubes printed below a 1.5\,mm diameter threshold suffered from severe material extrusion gaps and print-bed adhesion failures. These mechanical anomalies directly induced electrical discontinuity, requiring manual multimeter validation before operation.

\subsubsection{Controlled Technical Benchmark (Expert Operator)}\label{sec:technical-benchmark}
To fully decouple the underlying algorithm's performance from human learning curves, a formal technical benchmark was executed by an expert operator. This laboratory evaluation targeted the single-point interaction loop using the finalized 6-point pattern master layout. All technical diagnostic states were captured natively via Android Logcat streaming to record exact sequence profiles, including millisecond timestamp vectors ($T$) and sequence lengths ($k$).

\textbf{Block A: Baseline Reliability}
A test block comprising 100 consecutive trials was executed at a uniform, steady pace to determine baseline tracking performance. 
The system detected all 100 trials, but also identified 14 trials with anomalies in the recorded sequence lengths ($k$). In each of these trials, the recorded sequence length deviated directly from the expected master length ($k \neq 6$). 
However, these cases could be filtered out algorithmically. Therefore, only the trials with a valid sequence length of six touchpoints were considered.

An exact binomial test indicated that the acceptance of correct keys (N=86) is higher than the expected .95, p = .012 (1-sided). At our significance level of $5\%$, this result indicates that we have evidence that we can reject $Hypothesis~{H^1}_0$ and accept ${H^1}_1$ that correct keys are reliably accepted.

\textbf{Block B: Security Entropy and False Acceptance Analysis}
To quantify security robustness against unauthorized access and validate $Hypothesis~{H^2}_0$, a brute-force simulation block was conducted using 100 completely randomized, incorrect spatial paths. The system registered an observed false acceptance rate of 0.0\% (0 out of 100 bypass attempts successful), with every attack string terminating in a clean 'Not Recognized' flag. 

An exact binomial test indicated that the rejection rate of mismatching keys (N=100) is higher than the expected .95, p = .006 (1-sided). At our significance level of $5\%$, this result indicates that we have evidence that we can reject $Hypothesis~{H^2}_0$ and accept ${H^2}_1$ that the system reliably rejects mismatching keys.

Furthermore, the operational test successfully validated the integrated security lockout mechanism: upon registering 3 consecutive sequence failures, the application effectively blocked all subsequent processing for a hardcoded 10-second penalty window before re-enabling the matching loop. This combination of structural tracking criteria and time delays provides a powerful defense against automated replay mechanisms.

\textbf{Block C: Gestural High-Velocity Stress Testing}
To stress-test the operational limits of the parsing engine under rapid acceleration, 50 specialized trials were executed to evaluate the system’s sensitivity to extreme physical tracing speeds. Tracing the pattern sequence at maximum physical velocity yielded an observed success rate of 56.0\% (28 out of 50 successful validations). The remaining 22 interactions generated a 'Not Recognized' state. 
An exact binomial test indicated that the results of the stress test (N=50) are lower than the expected .95, p < .001 (1-sided). At our significance level of $5\%$, this result indicates that we have to reject our $Hypothesis~{H^3}_0$.

Log analysis indicates that the temporal deviations from the master template were small enough to satisfy the alignment criteria, meaning the matching algorithm itself did not reject the input based on timing deformations. Instead, the failures stem entirely from hardware-level constraints: at extreme interaction speeds, individual touch durations fell below the touchscreen’s native physical sampling window, causing the underlying operating system to skip discrete coordinate intersections and feed an incomplete spatial sequence to the application.

\begin{table}[h]
\caption{Quantitative results of the expert operator technical benchmark across the redefined evaluation blocks.}
\centering
\renewcommand{\arraystretch}{1.3}
\small
\begin{tabular}{|p{1.5cm}|p{1cm}|p{3cm}|p{3cm}|p{2cm}|}
\hline
\textbf{Evaluation Phase} & \textbf{Total Trials} & \textbf{Primary Log State} & \textbf{Observed Metric} & \textbf{Statistics} \\ \hline
\textbf{Block~A: Baseline} & 86 (100) & \texttt{RESULT: Recognized} & 100\% Success Rate & p = .012 (*) \\  \hline
\textbf{Block~B: Security} & 100 & \texttt{RESULT: Not Recognized} & 0.00\% False Acceptance Rate & p = .006 (**) \\ \hline
\textbf{Block~C: Fast Stress} & 50 & \texttt{RESULT: Not Recognized} & 56.00\% Success Rate &  p < 0.001 (***) \\ \hline
\end{tabular}
\normalsize
\label{tab:quantitative-results}
\end{table}

\subsubsection{Discussion}\label{sec:discussion}
As a passive, 3D-printed tangible designed for implicit \textit{2FA}, CapTokens demonstrates how internal conductive routing can be used to encode interactive input patterns on unmodified capacitive touchscreens. 

\textbf{Entropy and Security Potential}
The theoretical code space of CapTokens is determined by the number of available touch points ($n$) and the number of sequential steps ($k$) in the pattern. Assuming each touch point can be used repeatedly and independently, the number of possible spatial sequences is given by $n^k$.
For instance, with $n = 9$ available touch points and a sequence length of $k = 6$, the system yields $9^6 = 531441$ unique patterns. This value already exceeds the total number of valid Android unlock patterns, which is 389,112 when considering all pattern lengths from 4 to 9 and enforcing Android’s gesture constraints (no repeated points, no crossing lines, etc.)~\cite{Uellenbeck2013QuantifyingPatterns}. Unlike Android’s system, CapTokens do not impose a constraint on repeating points or gesture structure, giving them greater flexibility and entropy potential which is particularly relevant in security-sensitive applications.

Incorporating the temporal dimension, such as the time intervals between touches, further expands the effective code space and makes brute-force guessing significantly more difficult. Furthermore, CapTokens offer inherent resistance to observation-based attacks such as shoulder surfing or smudge analysis. Since the user does not touch the screen directly but interacts with an opaque tangible object, the input sequence is physically concealed during interaction. Without physical access to the tangible, reproducing the input sequence becomes significantly harder.

\textbf{Deployment Considerations and Fabrication Constraints}
CapTokens support implicit \textit{2FA} by combining physical possession of a tangible with knowledge of its correct use. This frictionless authentication model has usability advantages but also raises new considerations. If a CapToken is lost or stolen, the embedded pattern becomes vulnerable to misuse. To mitigate this risk, secure deployments should complement CapTokens with biometric or contextual verification. Even though the internal storage of patterns is sufficient for prototyping, a production deployment would require encrypted storage or hardware-backed keystore integration to protect pattern data against tampering or extraction.

The fabrication issues observed during the evaluation underscore the importance of considering manufacturing constraints early in the design process. Broad deployment will necessitate standardized printer profiles and highly resilient conductive filaments. Until then, CapTokens is suited for supervised or small-batch production, where manual quality control can be ensured.

\textbf{Comparison with Alternative Input Paradigms}
Compared to traditional PIN entry on touchscreens, CapTokens reduce the risk of shoulder surfing and smudge attacks by obscuring the input interaction through a physical object. Unlike biometric authentication methods such as fingerprint or face recognition, CapTokens do not require any sensors beyond the touchscreen itself and avoid issues related to biometric spoofing, sensor failure, or privacy concerns~\cite{Jain2004AnRecognition}. In contrast to physical keys or tokens, CapTokens enable a broader password space through their spatiotemporal structure.

In terms of usability, CapTokens introduce a moderate learning curve but benefit from tactile guidance and visual independence once the interaction is understood. It can be considered that its cognitive load is lower than complex alphanumeric passwords and comparable to pattern unlock systems, especially when the tangible layout mirrors familiar interfaces such as the Android unlock grid~\cite{Andriotis2014ComplexityMethod}. However, unlike most authentication methods, CapTokens require custom fabrication and currently lacks standardization, which limits scalability.

\subsubsection{Summary}
In conclusion, CapTokens demonstrate the technical feasibility of embedding authentication logic into a passive, power-free tangible object. While initial trials highlighted manufacturing challenges and usability constraints, the controlled benchmark validated the robustness of the tracking implementation --- confirming predictable hardware-bounded velocity limits, precise filtering, and an observed False Acceptance Rate of 0.0\% against malicious brute-force vectors. Although optimizing mechanical stability against transient capacitive bridging remains a key objective for high-stakes environments, the system offers a compelling, observation-resistant alternative to traditional touchscreen input methods.

\subsection{User Study}
\label{sec:user-study}

\subsubsection{Objectives and Study Design}
The goal of the user study was to investigate whether users could operate the developed tangibles and use them to enter data on a touchscreen. Entering four-digit numeric codes was chosen as a practical example task, modeled after entering a PIN at an ATM. The code entry served as an application scenario for examining the input process and not as a standalone study of an ATM application.

The study was designed as a task-based investigation. All participants used three tangibles in succession and entered three four-digit codes with each tangible. Each participant thus entered nine codes, or 36 individual digits. The focus was on input accuracy. In addition, the time intervals between consecutive completed code entries were evaluated.

\subsubsection{Participants}
Fifteen participants (8 men, 7 women) from the authors’ circle took part in the study. The average age was 36.6$\pm$17.48 years. The age range was from 22 to 80 years. All participants had experience with tablet computers or touchscreens. However, they were unfamiliar with tangibles in the form examined in this study. None of the participants was involved in the development of the method. Participation was voluntary and unpaid.

\subsubsection{Experimental Setup and Materials}
A Samsung Galaxy Tab S6 Lite (SM-P615) with a screen diagonal of 10.4~inches and Android~13 was used for the study. The tablet was placed on a table. Next to it was a stack containing the three tangibles to be used.

\begin{figure}[h]
    \centering
    \includegraphics[height=5cm]{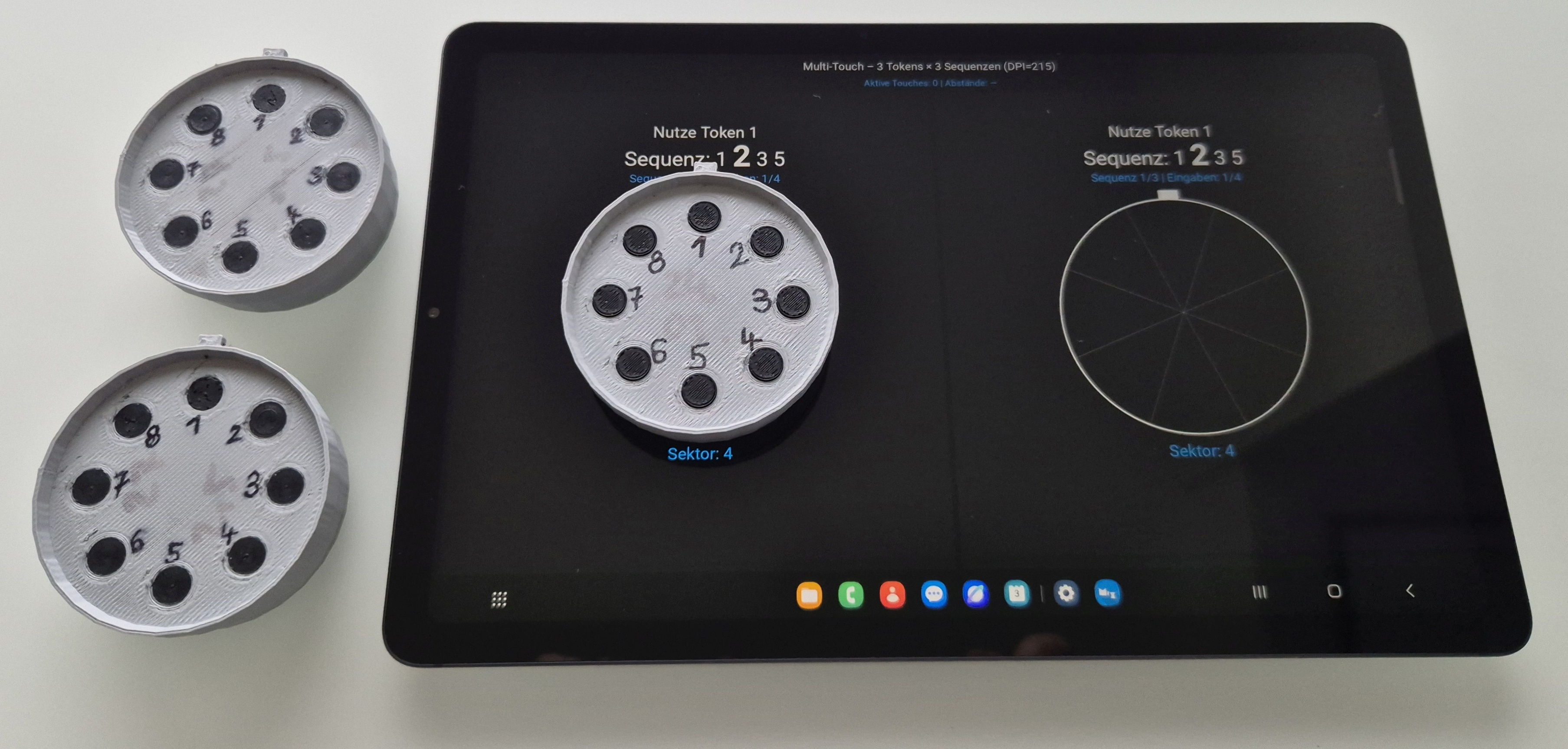}
    \caption{Photo of the test application along with the corresponding tangibles. These were to be placed in a circle on the left side of the tablet computer; the right side was used only for monitoring and displayed the touch events generated by the tangibles.}
    \label{fig:userStudy}
\end{figure}

The tangibles were manufactured using 3D printing with gray PLA filament and black Proto-Pasta Conductive PLA. Each was 6~cm wide and 2~cm high. The eight touch points on the top surface and the contact points on the bottom surface each had a diameter of 7~mm. A protrusion was attached to the top surface of the tangibles. Starting with a 1 at that touchpoint, the remaining touchpoints were numbered in ascending order clockwise (see~Fig.\ref{fig:userStudy}-left).

A custom-developed test application guided the participants through the tasks. The upper part of the screen displayed which tangible was to be placed on the touchscreen. Below that, the four-digit code to be entered appeared. The digit to be entered next was highlighted by a slightly enlarged display (see example 1\textbf{2}35 in Fig.\ref{fig:userStudy}). Each registered keystroke was acoustically confirmed by a typical keystroke system sound. The order of the codes was identical for all participants.

\subsubsection{Procedure}
Before the study began, the participants read and signed a consent form. They then received instructions on the data entry procedure, along with a brief demonstration. This was followed by a practice session that continued until the participants felt confident using the procedure. Any remaining questions were addressed before the actual test began.
The participants were informed that their entries and the data required for time analysis were being logged. It was explicitly emphasized that correct entry took precedence over completing the task as quickly as possible.

In the actual test, the participants placed the displayed tangible on the screen and used it to enter three predefined four-digit codes. The process was then repeated with the other two tangibles. The experimenters indicated when to switch tangibles. It was not possible to correct entries that had already been made during the test. The test ended after the nine codes had been entered. The total time required, including the briefing and practice phase, was approximately 15 minutes per person. 
After the test, the participants were given the opportunity to comment on the test and the tangible items.

\subsubsection{Metrics and Data Analysis}
Input accuracy was determined at the digit and code levels. At the digit level, each digit entered was compared to the specified value on a digit-by-digit basis. At the code level, an entry was considered correct only if all four digits in their respective positions matched the specified code. For both levels, the number of correct and incorrect entries, as well as the corresponding hit and error rates, were calculated.

The time metric was the duration between the completion of two consecutive code entries. Therefore, no time value was available for each person’s first code entry. With nine codes per person, this resulted in eight time intervals per person and thus a total of 120 potentially evaluable intervals.

This metric is referred to below as the code-related processing time. In addition to the actual entry, it also includes the orientation and preparation times between the completion of two code entries. It also includes the time required to switch between tangibles. Since these times were not recorded separately, neither the pure input duration from the first to the last keystroke nor the duration of a tangible switch can be determined in isolation.

\subsubsection{Hypotheses and Statistical Analysis}
The threshold for high input accuracy was set at $95\%$ before reviewing the data. 

Hypothesis~$H^{Z}_{0}:$ At the digit level, digits cannot be entered reliably ($\leq95\%$ success rate) by users.
Hypothesis~$H^{C}_{0}:$ At the code level, codes cannot be entered reliably ($\leq95\%$ success rate) by users.

For both levels, one-sided exact binomial tests were calculated. In addition, one-sided lower exact $>95\%$-confidence limits were determined. The tests were evaluated separately and without adjustment for multiple testing.

For simplicity, the binomial analyses modeled the entries as independent trials, each with a common probability of success. Since each person made multiple entries, the study design does not ensure independence. The p-values and confidence limits are therefore interpreted as model-dependent results. Possible dependence within individuals was not taken into account.

\subsubsection{Results}
The 15 participants entered a total of 135 four-digit codes consisting of 540 digits. Of these, 537 digits were entered correctly. This corresponds to a digit-based accuracy rate of $99.44\%$ and an error rate of $0.56\%$. The three incorrect digits were spread across two codes. Thus, 133 of the 135 codes were completely correct; the code-based success rate was $98.52\%$, and the error rate was $1.48\%$.
Table~\ref{tab:user-study-accuracy} summarizes the results at both levels of evaluation.

\begin{table}[htbp]
    \centering
    \caption{Input accuracy at the digit and code levels.}
    \label{tab:user-study-accuracy}
    \begin{tabular}{lrrrr}
        \hline
        Level & Total & Correct & Incorrect & Hit Rate \\
        \hline
        Digits        & 540 & 537 & 3 & $99.44\%$ \\
        4-digit codes & 135 & 133 & 2 & $98.52\%$ \\
        \hline
    \end{tabular}
\end{table}

The participants involved described the errors as accidental data entry mistakes. No technical malfunctions were observed during the study. Regardless of the suspected cause, the erroneous entries were included in the analysis, since the study examined whether the entries matched the specified sequence of digits.

\paragraph{Hypothesis Testing}
At the numerical level, the one-sided exact binomial test, assuming independent inputs, yielded a p-value of $(p = 3.96 \cdot 10^{-9}$).
The one-sided lower $95\%$ confidence limit was $98.57\%$, which was above the $95\%$ threshold. The null hypothesis $(H^{Z}_{0})$ was rejected under the assumed model at the $5\%$ significance level.

At the code level as well, the one-sided p-value was below 0.05
($(p = 0.0326$)).
The one-sided lower $95\%$ confidence limit was $95.41\%$. Thus, the null hypothesis $(H^{C}_{0})$ was also rejected under the assumed model. Table~\ref{tab:user-study-binomial} shows the results of both tests.

\begin{table}[htbp]
    \centering
    \caption{One-sided exact binomial tests with a $95\%$ confidence level. The confidence limits and p-values are based on the assumption of independent trials.}
    \label{tab:user-study-binomial}
    \begin{tabular}{lrr}
        \hline
        Level & One-sided p-value & Lower 95\% limit\\
        \hline
        Digits           & \(<0.001\) $^{(***)}$& 98.57\%\\
        Four-digit codes & \(0.033\) $  ^{(*)}$& 95.41\%\\
        \hline
    \end{tabular}
\end{table}

Both observed success rates were above the predetermined threshold. Under the simplifying assumptions of the binomial model, there was evidence at both levels of analysis of a probability of success exceeding $95\%$. However, the failure to account for potential dependencies among the inputs from the same individual limits the inferential statistical validity of these results.

\paragraph{Code-related processing time}
For the temporal analysis, $120$ evaluable intervals between consecutive completed code entries were available. The median code-related processing time was $5.945$~seconds. The first and third quartiles were $4.643$ and $9.084$ seconds, respectively. The mean was $6.68 \pm 4.67$~seconds.
The measured values thus show a noticeable variation. Possible causes include, for example, training effects and age distribution. However, it only makes sense to examine these factors in more detail in the context of a specific application.
In addition to the actual data entry, the time measurements also include the orientation and preparation phases between the completion of code entries, as well as any changes in tangible objects. They therefore describe the code-related processing time during the test procedure and not the isolated duration of the four keypresses.

\paragraph{Qualitative Feedback}
The feedback received after the test provided additional insights into possible improvements to the tangibles and the user interface. The slipperiness of the tangibles was the most frequently mentioned issue (four mentions). Two comments concerned the presentation of the test application: the display on the right side was described as distracting, and the instructions were described as too small. Two additional comments referred to the shape of the tangibles, with the square shape being preferred and the round shape perceived as somewhat confusing. The arrangement of the numbers, or numbering, was also discussed twice. Participants pointed out their familiarity with a standard \(3 \times 3\) numeric keypad. It was also noted that although the arrangement followed a clockwise order, the limitation to the digits 1 through 8 meant it did not correspond to a familiar clock face. The feedback suggests that further development should take into account, in particular, slip resistance, the readability and visual emphasis of the instructions, as well as the clarity of the number arrangement. The frequencies refer to the number of mentions and should not be interpreted as independent evaluations.

\subsubsection{Discussion}

The results show that, following a training and practice phase, the participants were able to use the developed tangibles to enter four-digit codes. The accuracy rates of $99.44\%$ at the digit level and $98.52\%$ at the code level indicate a high level of input accuracy under the conditions studied. Since the tangibles were previously unfamiliar to all participants, the study provides evidence of the method’s learnability. However, no conclusions can be drawn from this regarding immediate comprehensibility without instruction.

The results at the digit level are the most meaningful with regard to the underlying technology presented. The analysis at the code level is particularly relevant for specific applications. Thus, PIN-like tasks fall into the latter category, since even a single incorrect digit prevents a completely correct entry. The three incorrect digits were distributed across two codes and were described by the participants as accidental input errors. No technical malfunctions were observed. However, this self-reported information does not allow for a definitive determination of the causes of the errors. Since corrections were not possible during the test, the results describe the accuracy of uncorrected entries.

Under the assumed model, the one-sided binomial tests provided evidence at both levels of a probability of success above the predefined threshold of $95\%$. 
The time measurements represent the duration between two completed code entries. In addition to the actual entry, they also include orientation and preparation times, as well as a change of tangible, if applicable. An isolated assessment of entry speed is therefore not possible. Furthermore, entry accuracy was explicitly prioritized over speed.

The qualitative feedback provides starting points for further development. The slipperiness could be reduced by using a different printing material or a stabilizing frame; the effectiveness of such measures would need to be evaluated. The critical comments regarding the presentation concerned the test application and not directly the input technology, though they may have negatively influenced its use during the test. The design and arrangement of numbers should be tailored to specific applications and evaluated in appropriate, concrete studies.

The generalizability of the results is limited by the small sample, recruited from the authors’ own circle, as well as by the restriction to a single tablet model and the prototypes examined. All participants had experience with touchscreens, were able to practice individually for a short period beforehand, and received instructions on switching between tangibles. Furthermore, the identical code sequence and the small number of tasks do not allow for a clear distinction between task effects and practice effects. It is possible, however, that input accuracy and speed would increase with further practice.

Overall, the study supports the general applicability of tangibles with touchscreens. For specific areas of application, dedicated, user-specific samples should be recruited.

\section{Conclusion}\label{sec:conclusion}
\subsection{Contributions}\label{sec:summary_findings}
This paper examined the design and implementation of CapTokens—passive, 3D-printed tangibles that enable secure interaction on capacitive touchscreens. By integrating hidden conductive structures and utilizing algorithmically generated paths (A* routing), CapTokens enable the encoding of complex input patterns that function on conventional touchscreens (smartphones, tablet computers, laptops) without requiring additional hardware modifications. The system combines physical possession with embodied knowledge, thereby enabling an implicit form of two-factor authentication (2FA). In a study involving 15 participants, the tangibles were able to validate the entry of four-digit codes with a high degree of accuracy (99.44\% of digits and 98.52\% of codes). At the same time, the evaluation highlighted specific technical challenges such as capacitive bridging and manufacturing constraints related to the combination of materials. Nevertheless, CapTokens offer a promising foundation for cost-effective, battery-free, and privacy-friendly authentication that embeds the interaction logic directly into the object by merging algorithms with its physical form.

\subsection{Limitations and Outlook}\label{sec:limitations_outlook}
There are several promising directions for future work. The current implementation supports only single-point input sequences. Future work could revisit the stacked tangible approach with multi-point detection or simultaneous contact strategies to enable richer interaction patterns and higher entropy. The underlying pattern recognizer could also be extended to support more complex input behaviors, such as variable speed or pressure sensitivity. This could be achieved using probabilistic models or machine learning-based recognition techniques. Additional security could be achieved by avoiding geometric normalization and instead relying on absolute touch positions. Furthermore, the app could include multiple alignment markers, with only one of them resulting in a valid input which adds another layer of challenge for unauthorized users. These enhancements would improve robustness against input variability and further expand the system’s entropy potential.

From an accessibility perspective, formal testing with motor-impaired participants would validate and potentially refine CapTokens' tactile guidance features. While raised contact points and orientation markers offer promising cues, their actual effectiveness has not yet been tested. A future study involving visually impaired participants, or at minimum a structured survey, could inform necessary refinements to make CapTokens inclusive by design.

On the technical side, better filament materials or adaptive printer settings could improve robustness and scalability. Additionally, testing under real-world conditions such as cold fingers, dust, dirt, water, or screen protectors would provide valuable insight into CapTokens' real-world robustness beyond controlled lab conditions. Likewise, investigating the feasibility of mass production could help assess CapTokens' scalability for both industrial and personal application contexts. 

The physical shape of CapTokens is highly customizable. Any form factor is feasible as long as the internal conductive paths can be reliably integrated. This flexibility makes the system suitable for embedding authentication into personalized everyday objects, accessories, or toys. Beyond physical form, personalization could also extend to function: CapTokens' tangibles could be embedded with passive RFID tags or NFC chips to enable dual-mode authentication. This opens up use cases such as personalized car keys that unlock user-specific infotainment profiles after performing the capacitive interaction, or access to shared devices with individual privileges. Hybrid approaches that combine CapTokens with biometrics could offer layered security while maintaining ease of use. 

CapTokens' passive, printable design could enable lightweight and customizable security artifacts that require no power or network connectivity. For such systems to be deployed in real-world security contexts, they must achieve a high degree of reliability and consistency in sensing and in fabrication. The real-world applicability and effectiveness of CapTokens, particularly in comparison to existing \textit{2FA} methods, also remain to be demonstrated. So far, the system has been evaluated in a technical benchmark by a single expert operator and in an exploratory user study with 15 participants from the authors' circle. No formal security evaluation, e.g., of observation or replication attacks, has been conducted. As such, claims regarding its practical advantage or competitiveness must be treated as preliminary until validated through larger-scale, real-world testing. Moreover, usability for visually impaired users remains unproven and warrants dedicated study.

The underlying design principles explored in CapTokens may inform future approaches to secure, tangible interaction beyond the current implementation. This paper suggests that embedding interaction logic directly into the material and geometry of objects offers a compelling strategy for designing secure, intuitive, and power-free physical interfaces. Beyond authentication, the CapTokens principle could support domains such as tangible access control, physical-digital games, or educational tools --- particularly in scenarios where traditional input methods are impractical, insecure, or inaccessible.

\section*{Acknowledgments}
During the preparation of this manuscript, the authors used Gemini 3.5 Flash (Google) and Claude Opus 5.5 (Anthropic) to assist with drafting, language refinement, and code development support. All scientific decisions, study design choices, data collection, analysis, interpretation of results, and final manuscript content were determined, verified, and approved by the authors. The authors reviewed and edited all generated output and take full responsibility for the content of this publication.

\bibliographystyle{ieeetr}
\bibliography{bibliography.bib}

\end{document}